\documentclass[aps,prx,reprint,amsmath,amssymb,superscriptaddress]{revtex4-2}

\usepackage{graphicx}
\usepackage{bm}
\usepackage{xcolor}
\usepackage{siunitx}
\usepackage{hyperref}
\usepackage[utf8]{inputenc}
\usepackage{newunicodechar}
\newunicodechar{−}{-}

\newcommand{\LaThreeTwoSeven}{La$_3$Ni$_2$O$_7$}

\newcommand{\TSDW}{T_{\rm SDW}}
\newcommand{\Trho}{T_{\rho}}
\newcommand{\Tcr}{T_{\rm cr}}

\begin{document}

\title{Pressure disentangles the magnetic crossover and 120-K transport anomaly in the bilayer nickelate La$_3$Ni$_2$O$_7$}

\author{Rustem Khasanov}
 \email{rustem.khasanov@psi.ch}
 \affiliation{PSI Center for Neutron and Muon Sciences, 5232 Villigen PSI, Switzerland}

\author{Lauro B. Braz}
 \affiliation{Theoretische Physik III, Ruhr-Universit\"{a}t Bochum, D-44780, Bochum, Germany}
 \affiliation{Instituto de F\'{i}sica, Universidade de S\~{a}o Paulo, Rua do Mat\~{a}o 1371, S\~{a}o Paulo, S\~{a}o Paulo 05508-090, Brazil}

\author{Maksim S. Plekhanov}
 \affiliation{PSI Center for Neutron and Muon Sciences, 5232 Villigen PSI, Switzerland}

\author{Izabela Bia{\l}o}
 \affiliation{PSI Center for Neutron and Muon Sciences, 5232 Villigen PSI, Switzerland}
 \affiliation{Physik-Institut, Universit\"{a}t Z\"{u}rich, Winterthurerstrasse 190, CH-8057 Z\"{u}rich, Switzerland}

\author{Vahid Sazgari}
 \affiliation{Physik-Institut, Universit\"{a}t Z\"{u}rich, Winterthurerstrasse 190, CH-8057 Z\"{u}rich, Switzerland}

\author{Igor Plokhikh}
 \affiliation{PSI Center for Neutron and Muon Sciences, 5232 Villigen PSI, Switzerland}
 \affiliation{TU Dortmund University, Department of Physics, Dortmund, 44227, Germany}

\author{Thomas J. Hicken}
 \affiliation{PSI Center for Neutron and Muon Sciences, 5232 Villigen PSI, Switzerland}

\author{Mario Baumgartner}
 \affiliation{PSI Center for Neutron and Muon Sciences, 5232 Villigen PSI, Switzerland}

\author{Daniel D. Rivera}
 \affiliation{Instituto de F\'{i}sica, Universidade de S\~{a}o Paulo, Rua do Mat\~{a}o 1371, S\~{a}o Paulo, S\~{a}o Paulo 05508-090, Brazil}
 \affiliation{Department of Physics and Engineering Physics, Tulane University, New Orleans, LA 70118, USA}


\author{Luis G.~G.~V. Dias da Silva}
 \affiliation{Instituto de F\'{i}sica, Universidade de S\~{a}o Paulo, Rua do Mat\~{a}o 1371, S\~{a}o Paulo, S\~{a}o Paulo 05508-090, Brazil}

\author{Hubertus Luetkens}
 \affiliation{PSI Center for Neutron and Muon Sciences, 5232 Villigen PSI, Switzerland}

\author{Dariusz J. Gawryluk}
 \affiliation{PSI Center for Neutron and Muon Sciences, 5232 Villigen PSI, Switzerland}

\author{Zurab Guguchia}
 \affiliation{PSI Center for Neutron and Muon Sciences, 5232 Villigen PSI, Switzerland}

\author{Ilya M. Eremin}
 \affiliation{Theoretische Physik III, Ruhr-Universit\"{a}t Bochum, D-44780, Bochum, Germany}

\date{\today}

\begin{abstract}
The discovery of high-temperature superconductivity under pressure in the
bilayer nickelate La$_3$Ni$_2$O$_7$ has raised fundamental questions
about the electronic orders from which superconductivity emerges.
At ambient pressure, La$_3$Ni$_2$O$_7$ exhibits spin-density-wave (SDW)
order near $T_{\rm SDW}\simeq150$~K and a resistivity anomaly at
$\Trho\simeq120$--130~K, whose microscopic origin remains unclear.
Here, we address this question by combining zero-field muon-spin
rotation/relaxation (ZF-$\mu$SR) and electrical-transport measurements
under hydrostatic pressure with a theoretical analysis of the coupled
spin- and charge-ordered states.
ZF-$\mu$SR reveals that the high-field part of the internal
magnetic-field distribution consists of two distinct components.
Upon warming, the magnetic fraction associated with one of these
components is strongly suppressed at a characteristic crossover
scale $T_{\rm cr}\simeq130$--140~K.
Hydrostatic pressure clearly separates the three characteristic
temperature scales: $T_{\rm SDW}$ increases moderately,
$T_{\rm cr}$ remains nearly unchanged, and $\Trho$ is rapidly
suppressed. Near 2~GPa, the separation between $T_{\rm cr}$ and
$\Trho$ exceeds 40~K, with no corresponding reconstruction
of the static magnetic-field distribution at $\Trho$.
The comparison with theoretical descriptions of the $Amam$ and
polar $Am2m$ structures supports a scenario in which the SDW
develops within a pre-existing, structurally induced
charge-disproportionated background.
Our results strongly disfavor interpreting the 120--130~K
resistivity anomaly as the onset of additional static magnetic
order or a secondary checkerboard charge-ordering transition
accompanied by a substantial redistribution of the ordered
magnetic moments. More subtle electronic or structural changes
within the established SDW state, potentially involving the
lattice degrees of freedom, remain compatible with our observations.
\end{abstract}

\maketitle

\section{Introduction}

The discovery of pressure-induced superconductivity near 80~K in
La$_3$Ni$_2$O$_{7-\delta}$, followed by reports of superconducting
transition temperatures approaching 100~K in rare-earth-substituted
members of the bilayer Ruddlesden--Popper nickelate family, has stimulated
intense interest in these materials
\cite{Sun_Nature_2023,Hou_CPL_2023,Zhang_NatPhys_2024,Wang_PRX_2024,
Li_Nature_2026}.
At ambient and low pressures, La$_3$Ni$_2$O$_7$ exhibits two distinct
characteristic temperature scales. Static spin-density-wave (SDW) order
develops near $T_{\rm SDW}\simeq150$~K, whereas the electrical resistivity
shows an additional anomaly at $T_{\rho}\simeq120$--130~K
\cite{Wu_PRB_2001,Liu_SCMPA_2023,Chen_PRL_2024,
Khasanov_NatPhys_2025,Plokhikh_PRR_2026}.
The lower-temperature feature has often been discussed in terms of a
possible density-wave transition, but its microscopic origin and its
relation to the SDW state remain unresolved.

The nature of the upper temperature scale, around 150~K, is now
well established by several microscopic probes. Zero-field muon-spin
rotation/relaxation (ZF-$\mu$SR), nuclear magnetic resonance (NMR),
nuclear quadrupole resonance (NQR), resonant inelastic x-ray scattering
(RIXS), neutron diffraction, and Raman scattering consistently
identify magnetic ordering and related correlations associated
with the SDW state
\cite{Chen_PRL_2024,Khasanov_NatPhys_2025,Kakoi_JPSJ_2024,
Luo_CPL_2025,Yashima_JPSJ_2025,Yashima_arXiv_Am2m_2026,
Chen_NatCommun_2024,Plokhikh_PRR_2026,Chen_NatMater_2026,
He_NatCommun_Raman_2026,Gim_PRX_2026}.
In particular, ZF-$\mu$SR establishes bulk static magnetism,
while neutron studies resolve stripe-like SDW order, with
double-stripe and single-stripe structures reported in different
samples \cite{Plokhikh_PRR_2026,Chen_NatMater_2026}.
Polarization-resolved Raman measurements additionally reveal
symmetry-dependent electronic gap formation below $T_{\rm SDW}$
and magnetic excitations consistent with the SDW state
\cite{He_NatCommun_Raman_2026,Gim_PRX_2026}.
By contrast, the lower temperature scale, around 120--130~K,
is identified primarily through the resistive anomaly, and no
comparably direct microscopic signature of a separate ordered
state has been established.

\begin{figure}[t]
 \includegraphics[width=0.85\linewidth]{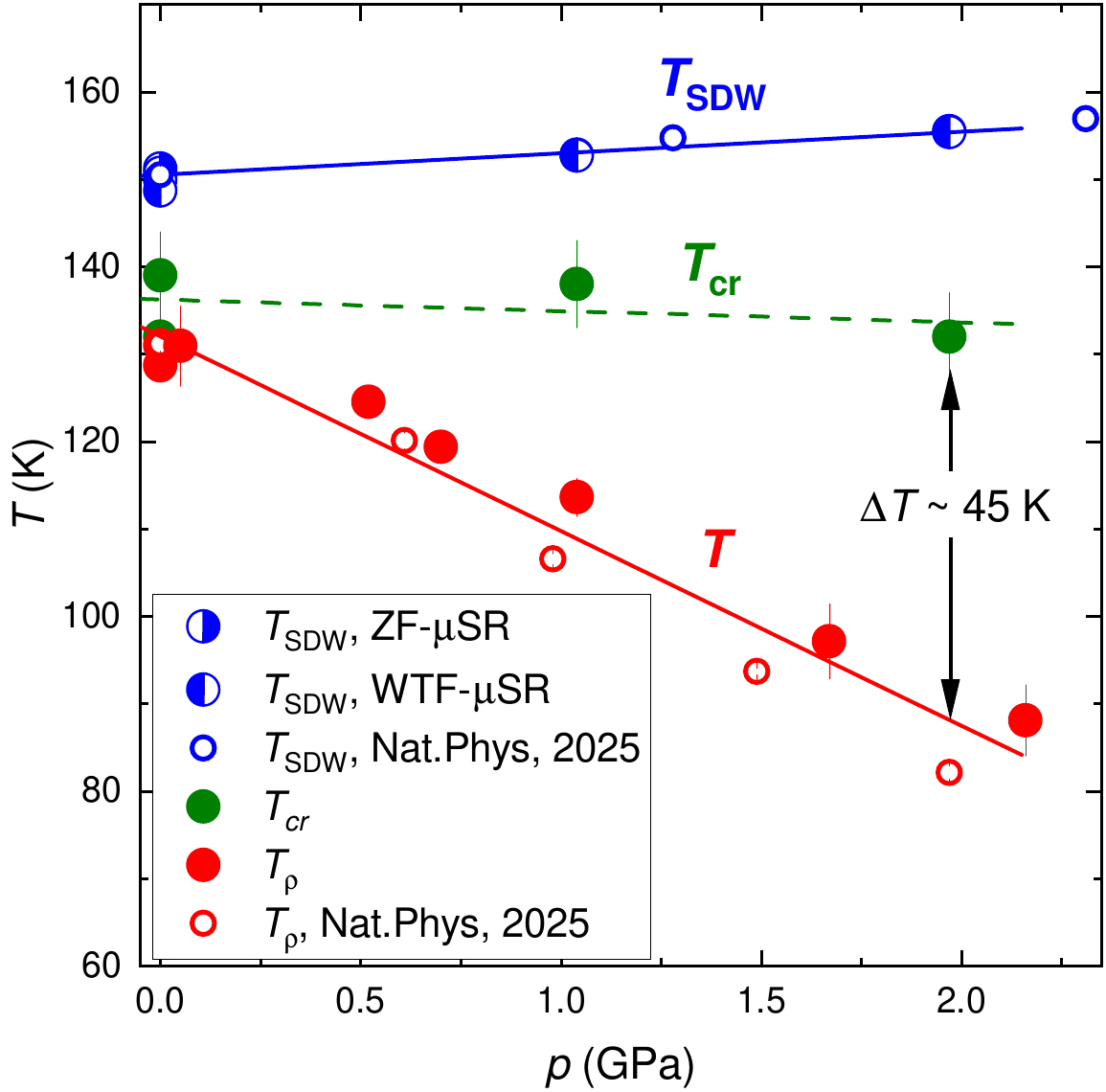}
 \caption{\label{fig:phase}
 Pressure dependence of the SDW transition temperature $T_{\rm SDW}$,
 the magnetic crossover scale $T_{\rm cr}$, and the resistivity-minimum
 temperature $\Trho$ in La$_3$Ni$_2$O$_7$.
 The present ZF- and WTF-$\mu$SR estimates of $T_{\rm SDW}$ are
 shown together with the ZF-$\mu$SR results of
 Ref.~\onlinecite{Khasanov_NatPhys_2025}; only ZF-derived
 $T_{\rm SDW}$ values from the two studies enter the common linear fit
 (solid blue line). The present WTF-derived values are shown as an
 independent comparison and are not included in this fit.
 The green dashed line is a linear fit to the present $T_{\rm cr}$ data;
 the two ambient-pressure estimates from GPS and GPD are retained separately.
 The red solid line is a combined linear fit to the resistivity-minimum
 temperatures $\Trho$ from the present measurements (filled symbols)
 and Ref.~\onlinecite{Khasanov_NatPhys_2025} (open symbols),
 determined using the same minimum-position criterion.
 The separation between $T_{\rm cr}$ and $\Trho$ exceeds
 40~K near 2~GPa. The fitted coefficients are given in
 Eq.~(\ref{eq:pressure_scales}).}
\end{figure}

The two temperature scales also exhibit markedly different pressure
dependences. The SDW transition in La$_3$Ni$_2$O$_7$ shifts moderately to
higher temperature with increasing pressure
\cite{Khasanov_NatPhys_2025,Zhao_SciBull_2025}. A similar pressure-induced
increase of the magnetic ordering temperature was observed by $\mu$SR in
the closely related bilayer nickelate La$_2$PrNi$_2$O$_{6.96}$
\cite{Khasanov_PRR_La2Pr_2025}. By contrast, the lower resistive anomaly
shifts rapidly to lower temperature under pressure, as reported in several
transport studies
\cite{Wu_PRB_2001,Hou_CPL_2023,Wang_PRX_2024,Khasanov_NatPhys_2025,
Liu_arXiv_Transport_2026}. Figure~\ref{fig:phase}
summarizes the pressure evolution of these two scales.
The opposite pressure tendencies clearly distinguishes the onset of SDW order
from the lower transport anomaly.

Complementary experimental evidence points to an important role of the
electronic and lattice degrees of freedom in the lower-temperature anomaly.
Oxygen-isotope substitution shifts $\Trho$ while leaving
$T_{\rm SDW}$ essentially unchanged
\cite{Khasanov_PRR_OIE_2026}, providing direct evidence for lattice
involvement in the lower-temperature phenomenon. Optical spectroscopy
reveals a pronounced modification of the low-energy electronic response
in approximately the same temperature range
\cite{Liu_NatCommun_2024}. At the same time, no comparably pronounced
thermodynamic anomaly has been resolved near 120~K
\cite{Liu_SCMPA_2023}, whereas NMR and NQR measurements predominantly
identify charge and magnetic responses on a temperature scale close to the
SDW transition
\cite{Kakoi_JPSJ_2024, Luo_CPL_2025, Yashima_JPSJ_2025}.
Taken together, these observations make the assignment of the
120--130~K feature to a separate conventional density-wave transition far
from obvious.

Structural, magnetic, and theoretical studies provide further
insight into this issue. Neutron diffraction on the same
La$_3$Ni$_2$O$_7$ sample studied here established double-stripe
SDW order with two magnetic propagation vectors,
$(q_x,\frac{1}{2},0)$ with $q_x=0$ and $1/2$, associated with
two distinct magnetic stacking configurations
\cite{Plokhikh_PRR_2026}.
Complementary crystallographic work proposes a polar
$Am2m$ structure with inequivalent Ni sites and checkerboard
charge disproportionation already present at high temperature
\cite{Misawa_arXiv_2026}.
Additional support for the polar $Am2m$
structure of nearly stoichiometric La$_3$Ni$_2$O$_7$
comes from single-crystal X-ray diffraction measurements
under hydrostatic pressure \cite{Sasaki_arXiv_2026}.
A reanalysis of $^{139}$La-NQR spectra within the
$Am2m$ structure independently supports inequivalent
local environments and a large--tiny spin-stripe SDW
state associated with the inequivalent Ni sites
\cite{Yashima_arXiv_Am2m_2026}.
Together with theoretical evidence for strong coupling
between the double-stripe SDW state and the charge sector
\cite{Braz_arXiv_2026}, these findings suggest that
magnetic order can develop within a pre-existing
charge-modulated background, without requiring a
separate bulk charge-ordering transition near
120--130~K.

In the present work, we combine zero-field $\mu$SR and
electrical-resistivity measurements under hydrostatic pressure with a
theoretical analysis of the coupled spin- and charge-ordered states in
\LaThreeTwoSeven. Across the investigated pressure range, ZF-$\mu$SR
measurements show that the high-field peak of the internal-field
distribution is split into two distinct components. Upon warming, the
magnetic fraction associated with one of these components is strongly
suppressed at a characteristic crossover scale
$T_{\rm cr}\simeq130$--140~K.
At ambient pressure, the three characteristic temperatures,
$T_{\rm SDW}$, $T_{\rm cr}$, and $\Trho$, lie within a relatively
narrow temperature interval. Hydrostatic pressure clearly separates
all three temperature scales (Fig.~\ref{fig:phase}):
$T_{\rm SDW}$ increases moderately, $T_{\rm cr}$ remains nearly
pressure independent, and $\Trho$ is rapidly suppressed.
Near 2~GPa, the separation between $T_{\rm cr}$ and $\Trho$
exceeds 40~K. No corresponding anomaly is observed in either
the internal fields or the magnetic fractions upon crossing
the pressure-dependent $\Trho(p)$.
The theoretical comparison shows that the structural inequivalence
of the Ni sites in the polar $Am2m$ phase naturally leads to the
differentiation of their ordered magnetic moments already at the
onset of the SDW instability. By contrast, the double-stripe SDW
solution obtained for the $Amam$ structure within our mean-field
calculations exhibits equivalent moment amplitudes. Together with
the persistence of distinct local magnetic environments throughout
the magnetically ordered state, these results lend support to the
$Am2m$ scenario, although they do not uniquely establish the
underlying crystallographic symmetry.
Our combined experimental and theoretical results do not support
the interpretation of the 120--130~K resistive anomaly in terms
of a secondary charge-ordering transition accompanied by a
substantial redistribution of the ordered magnetic moments.

The paper is organized as follows. Section~\ref{sec:methods} describes the
experimental procedures, data-analysis methods, and theoretical framework.
Section~\ref{sec:results} presents the experimental results, including the
ambient-pressure $\mu$SR response, the pressure evolution of the magnetic
crossover, and the pressure-dependent resistivity measurements.
Section~\ref{sec:theory} introduces the theoretical description of the
spin- and charge-ordered states in the $Amam$ and $Am2m$ structures and
their evolution under pressure. Section~\ref{sec:discussion} discusses the
experimental findings in the context of these theoretical scenarios, with
particular emphasis on the nature of the SDW state, the origin of the
120--130~K resistive anomaly, and the separation of the magnetic and
transport scales under pressure. The conclusions follow in Sec.~\ref{sec:conclusions}.

\section{Experimental details, data analysis, and theoretical methods}
\label{sec:methods}

\subsection{Sample preparation and characterization}
\label{sec:sample}

The \LaThreeTwoSeven\ sample investigated in the present study was previously
characterized in detail by neutron and synchrotron powder diffraction,
thermogravimetric analysis, and $\mu$SR measurements in
Ref.~\onlinecite{Plokhikh_PRR_2026}. The sample is nearly oxygen
stoichiometric and can be described as La$_3$Ni$_2$O$_{7-\delta}$ with an
oxygen deficiency $\delta=0.01(1)$. It contains only a small, approximately
4\%, La$_4$Ni$_3$O$_{10}$ impurity phase. Details of the sample synthesis
and structural characterization are given in
Ref.~\onlinecite{Plokhikh_PRR_2026}.

\subsection{Experimental techniques}
\label{sec:experiments}

Zero-field (ZF) and weak-transverse-field (WTF) $\mu$SR measurements were
performed at the Paul Scherrer Institute (PSI, Switzerland). High-statistics
ambient-pressure ZF measurements were carried out on the low-background
General Purpose Surface (GPS) $\mu$SR spectrometer \cite{Amato_RSI_2017}. A second zero-pressure data set,
together with measurements at pressure $p\simeq1.04$ and 1.97~GPa, was obtained on the
General Purpose Decay (GPD) spectrometer using the high-pressure setup
\cite{Khasanov_HPR_2016,Khasanov_JAP_2022}. Complementary WTF-$\mu$SR
measurements were used to determine the temperature dependence of the
magnetic volume fraction and the SDW transition temperature at each
pressure; the corresponding data and analysis are presented in the
Supplemental Material~\cite{SupplementalMaterial}. The $\mu$SR data were analyzed using the MUSRFIT
software package \cite{Suter_PhysProc_2012}.

In the $\mu$SR under pressure experiments, quasi-hydrostatic pressure was generated
using a double-walled clamp-type pressure cell made of nonmagnetic MP35N alloy
\cite{Khasanov_HPR_2016,Khasanov_JAP_2022}. Daphne 7373 oil was used as
the pressure-transmitting medium. The pressure at low temperature was
determined from the pressure-induced shift of the superconducting transition
temperature of a small indium piece placed inside the pressure cell together
with the sample. The $\mu$SR pressure-cell setup and experimental procedure
otherwise follow those described in
Ref.~\onlinecite{Khasanov_HPR_2016}.

Electrical-transport measurements were performed on the same
\LaThreeTwoSeven\ sample used in the present $\mu$SR study. The
zero-field electrical resistivity was measured as a function of
temperature under hydrostatic pressures of 0.0, 0.05, 0.52, 0.70, 1.04, 1.67,
and 2.16~GPa. Daphne 7373 oil was used as the pressure-transmitting
medium. The pressure was determined from the pressure-induced shift
of the superconducting transition temperature of a small Sn manometer
placed together with the sample. The high-pressure transport setup
and procedure follow those used in our previous measurements
\cite{Khasanov_NatPhys_2025,Khasanov_PRR_La4310_2026}.

\subsection{$\mu$SR data-analysis procedure}
\label{sec:musr_analysis}

The measured time evolution of the ZF-$\mu$SR asymmetry $A(t)$ was described
as the sum of sample (s) and background (bg) contributions, following
Refs.~\onlinecite{Khasanov_NatPhys_2025,Khasanov_PRR_La2Pr_2025}:
\begin{equation}
 A(t)=A_{\rm s}
 \left[f_m P_{\rm s,m}(t)+(1-f_m)P_{\rm s,nm}(t)\right]
 +A_{\rm bg}P_{\rm bg}(t),
 \label{eq:asymmetry}
\end{equation}
where $A_{\rm s}$ and $A_{\rm bg}$ are the initial asymmetries associated
with muons stopping in the sample and in the background, respectively.
The sample contribution is further separated into magnetic and nonmagnetic
parts, with relative volume fractions $f_m$ and $1-f_m$, respectively.
The corresponding muon-spin polarization functions are denoted by
$P_{\rm s,m}(t)$ and $P_{\rm s,nm}(t)$. The polarization of the
nonmagnetic sample fraction is characterized by a weak relaxation arising
predominantly from the distribution of nuclear dipolar fields and does not
exhibit the rapid depolarization or coherent oscillations associated with
static electronic magnetism.

\begin{figure*}[htb]
 \includegraphics[width=0.9\linewidth]{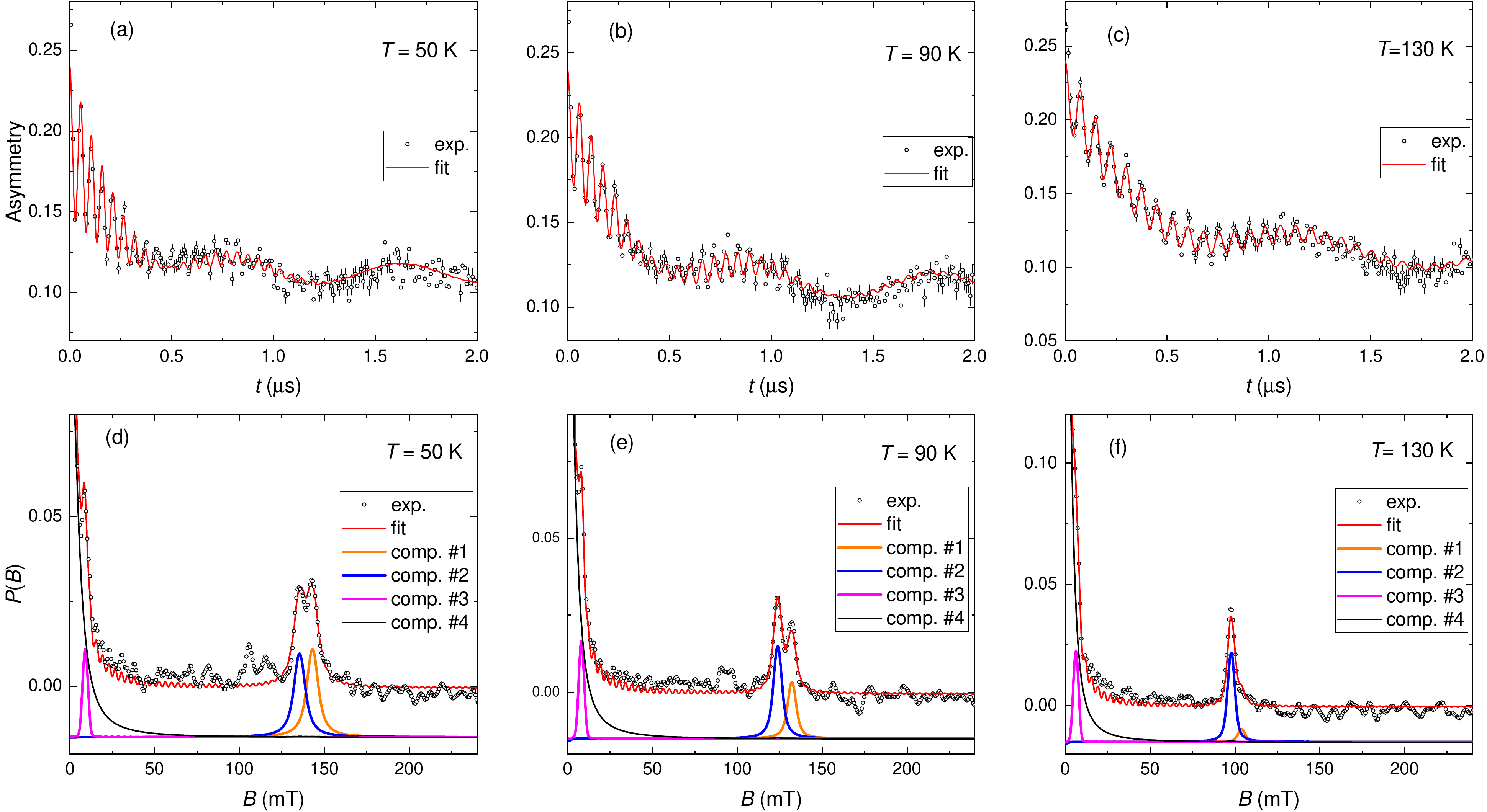}
 \caption{\label{fig:spectra}
 Representative ZF-$\mu$SR time spectra of \LaThreeTwoSeven\
 measured at ambient pressure
 using the low-background GPS spectrometer
 at (a) 50, (b) 90, and (c) 130~K, and the corresponding
 magnetic-field distributions $P(B)$ in (d)--(f), obtained
 by Fourier transforming the time-domain spectra.
 Symbols denote the experimental data. The solid lines
 in (a)--(c) are fits of Eq.~(\ref{eq:asymmetry}),
 with the magnetic polarization described by
 Eq.~(\ref{eq:polarization}).
 In (d)--(f), the red curves are the Fourier transforms
 of the fitted time-domain functions, and the colored
 curves represent the separate magnetic components.
 At low temperature, the high-field response is
 resolved into two components. On warming, the magnetic
 fraction associated with component 1 is strongly
 suppressed, while components 2 and 3 remain resolved.}
\end{figure*}

In our previous $\mu$SR studies of La$_3$Ni$_2$O$_7$ and
La$_2$PrNi$_2$O$_7$, the magnetic response assigned to the intrinsic
327 phase was described using three components, with the high-field
oscillating response represented by a single contribution
\cite{Khasanov_NatPhys_2025,Khasanov_PRR_La2Pr_2025,
Plokhikh_PRR_2026}. Additional weak responses associated with minority
impurity phases, when present, were identified separately
\cite{Plokhikh_PRR_2026}. The substantially improved statistics of the
present GPS measurements resolve the intrinsic high-field response of the
327 phase into two closely spaced oscillating components, as demonstrated
in Fig.~\ref{fig:spectra} and discussed in Sec.~\ref{sec:results}.
The magnetic polarization of the 327 phase is therefore described here
using four magnetic components:
\begin{equation}
 P_{\rm s,m}(t)=
 \frac{2}{3}\sum_{i=1}^{4}
 f_i e^{-\lambda_{{\rm T},i}t}
 \cos(\gamma_\mu B_{{\rm int},i}t)
 +\frac{1}{3}e^{-\lambda_{\rm L}t},
 \label{eq:polarization}
\end{equation}
with $\sum_{i=1}^{4}f_i=1$.
Here $\gamma_\mu=2\pi\times135.5$~MHz/T is the muon gyromagnetic ratio,
$B_{{\rm int},i}$ is the characteristic internal magnetic field associated
with the $i$th magnetic component, and $f_i$ is its relative fraction within
the magnetic contribution, so that the corresponding fraction of the entire
sample is $f_m f_i$. Components 1 and 2 represent the two resolved
high-field oscillating contributions, component 3 the low-field oscillating
contribution, and component 4 the broad, fast-relaxing magnetic contribution
without a resolvable precession frequency ($B_{\rm int,4}=0$).
This convention denotes an unresolved precession frequency; it does not imply that the muons experience zero microscopic magnetic field.
The parameter $\lambda_{{\rm T},i}$ is the transverse relaxation rate of the $i$th
component. The longitudinal relaxation rate $\lambda_{\rm L}$ characterizes
the relaxation of the nonprecessing longitudinal component. The factors
$2/3$ and $1/3$ arise from powder averaging of randomly oriented static
internal fields. For a polycrystalline sample, $2/3$ of the initial
muon-spin polarization is transverse to the local magnetic-field direction
and therefore contributes to the precessing signal, whereas the remaining
$1/3$ is longitudinal to the local field and forms the nonprecessing
contribution
\cite{Amato_Morenzoni_2024,Blundell_MuonSpectroscopy_2021,
Yaouanc_Reotier_2011}.

The term $A_{\rm bg}P_{\rm bg}(t)$ in Eq.~(\ref{eq:asymmetry}) accounts for
muons that do not stop in the sample. In the ambient-pressure measurements
performed on the GPS spectrometer, the background contribution is negligible,
since nearly all implanted muons stop in the sample. In the pressure-cell
measurements, approximately 40\% of the implanted muons stop in the MP35N
cell walls, resulting in a substantial background contribution. The
pressure-cell signal was therefore included explicitly in the analysis
through $P_{\rm bg}(t)$, with its temperature dependence characterized
independently following the procedure described in
Ref.~\onlinecite{Khasanov_HPR_2016}.

\subsection{Theoretical approach}
\label{sec:theory_methods}

The theoretical analysis combines density-functional-theory (DFT) calculations with an interacting low-energy description of the $Amam$ and $Am2m$ structures. We employ a bilayer two-orbital tight-binding Hamiltonian that explicitly accounts for the two in-plane Ni sites and the two Ni $e_g$ orbitals in each layer~\cite{Wang2024ElectronicMagneticNickelate}. The reduced symmetry of the $Am2m$ structure is modeled by introducing a staggered on-site potential between the crystallographically inequivalent Ni sites, thereby inducing a checkerboard charge disproportionation. This minimal description retains the hopping parameters of the $Amam$ structure and captures the characteristic lifting of the band degeneracy associated with the structural symmetry reduction. The resulting electronic instabilities and their pressure evolution are investigated within an unrestricted Hartree–Fock approximation following Ref.~\onlinecite{Braz2026SignaturesMultiorbital} and using $U = 1.65$~eV and $J_H = U/4$. The primary objective of this approach is to identify the qualitative consequences of the structural Ni-site inequivalence for the development of magnetic order, rather than to provide a quantitative description of all experimentally observed magnetic energy scales.

The DFT calculations were performed using the projector-augmented-wave
method \cite{paw} as implemented in the Vienna \textit{Ab initio} Simulation
Package (VASP) \cite{vasp1,vasp2}, with exchange-correlation effects treated
within the generalized-gradient approximation using the
Perdew--Burke--Ernzerhof functional \cite{Perdew1996}. Experimental crystal
structures were kept fixed, with a plane-wave cutoff of 600~eV and a
$\Gamma$-centered $12\times12\times12$ $k$-point mesh. Further details of
the electronic-structure calculations and validation of the low-energy
model against the DFT band structures are provided in the Supplemental
Material.

\section{Results} \label{sec:results}

\subsection{Ambient-pressure internal-field distribution and magnetic fractions}

Figure~\ref{fig:spectra} shows representative ZF-$\mu$SR time spectra
measured at 50, 90, and 130~K, together with the corresponding
magnetic-field distributions $P(B)$ obtained from their Fourier transforms.
The high-field response in the range $0.10$--$0.15$~T, treated predominantly as
a single fast-precessing contribution in
Refs.~\onlinecite{Khasanov_NatPhys_2025,Plokhikh_PRR_2026,
Khasanov_PRR_La2Pr_2025}, is resolved by the present high-statistics
measurements into two closely spaced components. This splitting is clearly
visible in $P(B)$ at 50 and 90~K
[Figs.~\ref{fig:spectra}(d) and \ref{fig:spectra}(e)], where components 1
and 2 form two distinct high-field peaks.
The two high-field components exhibit markedly different temperature
dependences. On warming, the fraction associated with component 1 decreases
progressively and is strongly suppressed by 130~K, whereas component 2
remains clearly resolved.
The solid lines in Figs.~\ref{fig:spectra}(a)--(c) are fits of
Eq.~(\ref{eq:asymmetry}), with the magnetic polarization described by
Eq.~(\ref{eq:polarization}), to the time-domain data.

\begin{figure}[htb]
 \includegraphics[width=0.7\linewidth]{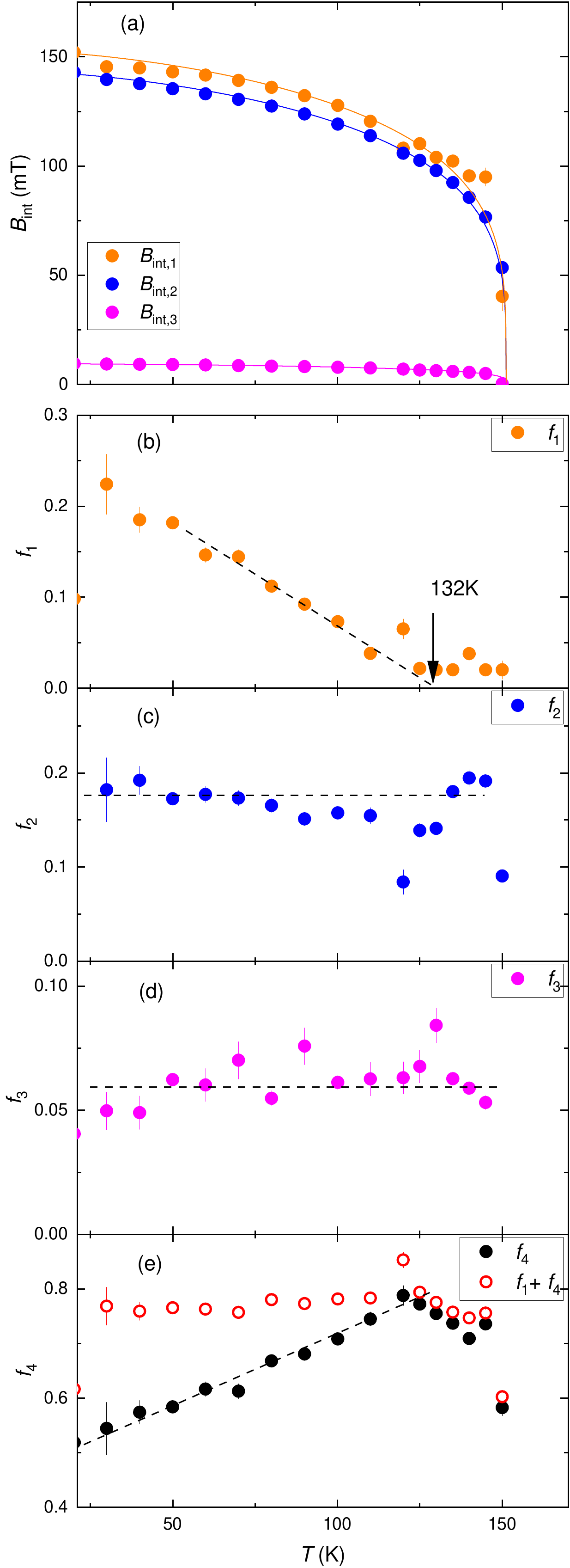}
 \caption{\label{fig:gps}
 (a) Temperature dependence of the three resolved internal fields
 $B_{{\rm int},1}$, $B_{{\rm int},2}$, and $B_{{\rm int},3}$.
  The solid curves follow Eq.~(\ref{eq:powerlaw}), yielding
 $\TSDW=151.2$~K. (b)--(e) Relative magnetic fractions
 $f_1$, $f_2$, $f_3$, and $f_4$, respectively. The dashed line in
 panel (b) denotes the linear extrapolation used to define the crossover
 scale $\Tcr=132$~K. Open symbols in panel (e) show the sum $f_1+f_4$,
 which remains approximately constant over the temperature range in which
 $f_1$ is suppressed. The dashed horizontal lines in
 panels (c) and (d) are guides to the eye.}
\end{figure}

Figure~\ref{fig:gps} summarizes the parameters obtained from fits to the
high-statistics ambient-pressure data. Panel~(a) shows the temperature
dependences of the three resolved internal fields $B_{{\rm int},1}$,
$B_{{\rm int},2}$, and $B_{{\rm int},3}$, while
Figs.~\ref{fig:gps}(b)--(e) show the relative magnetic fractions
$f_1$, $f_2$, $f_3$, and $f_4$, respectively.

Figure~\ref{fig:gps}(a) implies that the two high-field components
$B_{{\rm int},1}$ and $B_{{\rm int},2}$ remain well separated over a broad
temperature range, whereas $B_{{\rm int},3}$ corresponds to the
substantially smaller low-field contribution. All three internal fields
decrease smoothly on warming toward the SDW transition. Their overall
temperature evolution is consistent with previous $\mu$SR measurements of
\LaThreeTwoSeven\
\cite{Chen_PRL_2024,Khasanov_NatPhys_2025}.

\begin{figure*}[htb]
 \includegraphics[width=0.9\linewidth]{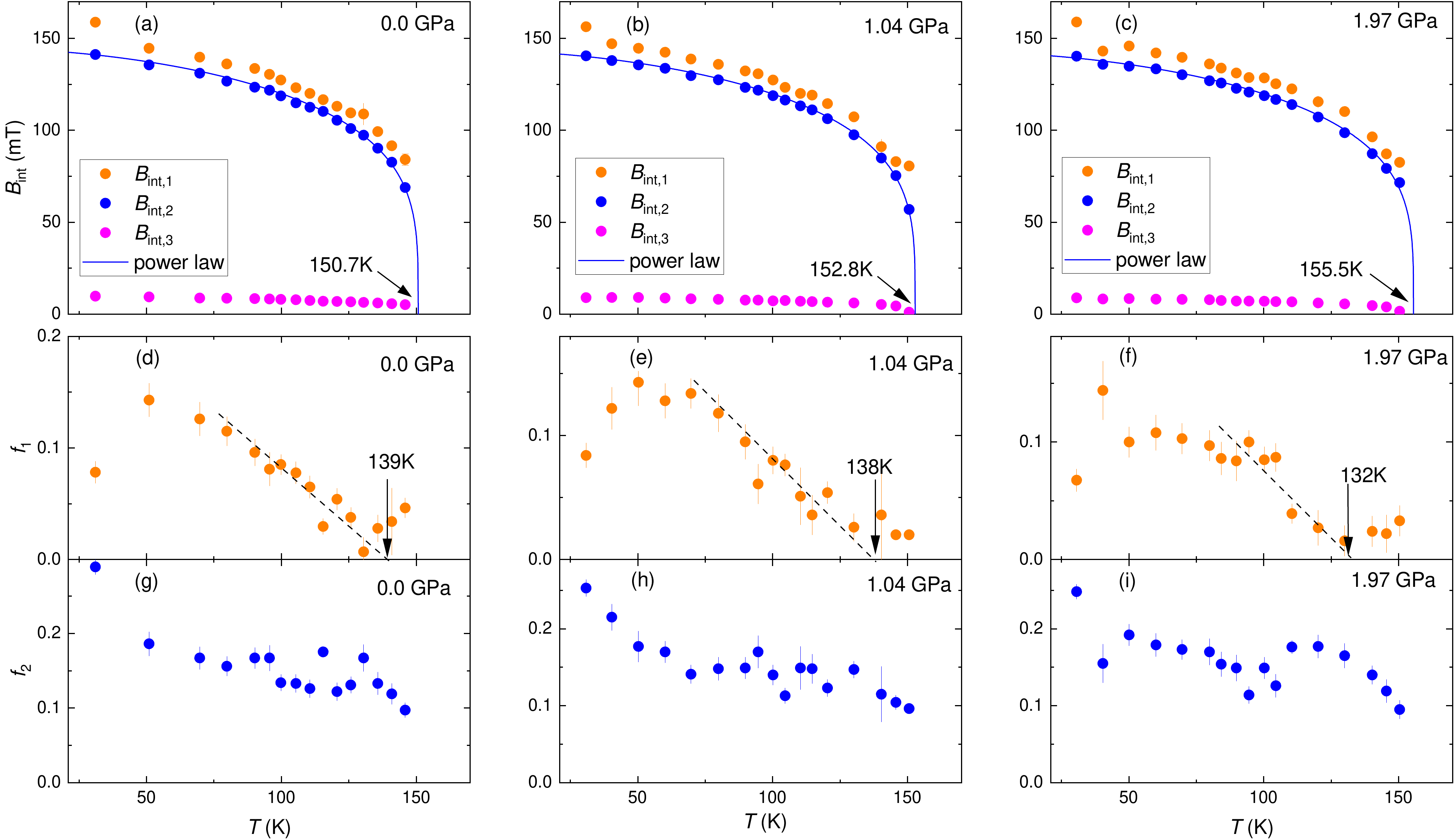}
 \caption{\label{fig:gpd}
 Temperature dependence of the ZF-$\mu$SR parameters measured
 on the GPD spectrometer with the pressure-cell setup at
 0~GPa [left column, panels (a), (d), and (g)], 1.04~GPa [middle column,
 panels (b), (e), and (h)], and 1.97~GPa [right column, panels (c), (f),
 and (i)]. Top row: internal fields $B_{{\rm int},1}$,
 $B_{{\rm int},2}$, and $B_{{\rm int},3}$; solid curves represent
 fits to Eq.~(\ref{eq:powerlaw}). Middle row: fraction $f_1$; dashed lines
 denote the extrapolations used to determine $\Tcr$. Bottom row: fraction
 $f_2$. The extracted values are
 $\TSDW\simeq150.7$, 152.8, and 155.5~K and
 $\Tcr\simeq139$, 138, and 132~K at 0, 1.04, and 1.97~GPa,
 respectively.}
\end{figure*}

The temperature dependence of the internal fields was parameterized by
\begin{equation}
 B_{\rm int}(T)=B_{\rm int}(0)
 \left[
 1-\left(\frac{T}{\TSDW}\right)^\alpha
 \right]^\beta ,
 \label{eq:powerlaw}
\end{equation}
with $\alpha=1.58$ and $\beta=0.26$ fixed to the ambient-pressure values
reported in Ref.~\onlinecite{Khasanov_NatPhys_2025}. The fit was performed
to the dominant high-field component $B_{{\rm int},2}(T)$. The curves for
$B_{{\rm int},1}(T)$ and $B_{{\rm int},3}(T)$ were obtained using the same
temperature dependence, with only the corresponding $B_{\rm int}(0)$
values varied. The resulting SDW transition temperature is
$\TSDW\simeq151.2$~K.

The magnetic fractions shown in Figs.~\ref{fig:gps}(b)--(e) reveal that the
most pronounced temperature evolution occurs in $f_1$ and $f_4$. On
warming, $f_1$ decreases nearly monotonically, and a linear extrapolation of
the central part of $f_1(T)$ toward zero yields the characteristic crossover
scale $\Tcr\simeq132$~K, Fig.~\ref{fig:gps}(b). Over essentially the same
temperature interval, the nonoscillating, fast-relaxing magnetic fraction
$f_4$ increases from about one half to more than two thirds of the magnetic
contribution, Fig.~\ref{fig:gps}(e). Importantly, the sum $f_1+f_4$, also
shown in Fig.~\ref{fig:gps}(e), remains approximately constant over the
temperature range in which $f_1$ is suppressed. This demonstrates that the
decrease of $f_1$ is largely compensated by the increase of $f_4$ and
provides direct evidence for a redistribution between these two magnetic
components rather than a loss of the magnetic fraction associated with
component 1 from the magnetically ordered state. The other two oscillating
magnetic fractions, $f_2$ and $f_3$, remain approximately temperature
independent over the same temperature range and show no comparable anomaly.

\subsection{Pressure evolution of the crossover scale $T_{\rm cr}$}

Using the definition of $\Tcr$ established from the high-statistics
ambient-pressure data, Fig.~\ref{fig:gps}(b), we next determine its pressure
dependence from the high-pressure measurements. Figure~\ref{fig:gpd} shows
the temperature dependences of the internal fields $B_{{\rm int},1}$,
$B_{{\rm int},2}$, and $B_{{\rm int},3}$, together with the magnetic
fractions $f_1$ and $f_2$, measured at $p=0$, 1.04, and
1.97~GPa.

The internal fields decrease smoothly with increasing temperature at all
pressures. Fits of Eq.~(\ref{eq:powerlaw}) to the temperature dependence
of the dominant component $B_{{\rm int},2}$ yield
$\TSDW\simeq150.7$~K at zero pressure, 152.8~K at 1.04~GPa, and
155.5~K at 1.97~GPa, reproducing the pressure-induced enhancement of the
SDW transition reported previously
\cite{Khasanov_NatPhys_2025}. The crossover scales obtained from
$f_1(T)$ are $\Tcr\simeq139$, 138, and 132~K at 0, 1.04, and 1.97~GPa,
respectively. The second high-field fraction $f_2$ shows no corresponding
anomaly over the same temperature interval.

The difference between the
zero-pressure estimates obtained on GPS ($T_{\rm cr}\simeq132$~K) and GPD
($T_{\rm cr}\simeq139$~K) reflects the intrinsically broad character of this feature:
$\Tcr$ is inferred from an extrapolation of the gradual suppression of
$f_1$, rather than from a sharp anomaly. The two measurements also differ
in counting statistics, background contribution, temperature sampling, and
fit stability, with the GPD spectra containing the substantial pressure-cell
background described above. We therefore regard $\Tcr$ as a crossover scale
rather than a sharply defined transition temperature.

\subsection{Pressure evolution of the transport anomaly}

\begin{figure}[htb]
 \includegraphics[width=0.8\linewidth]{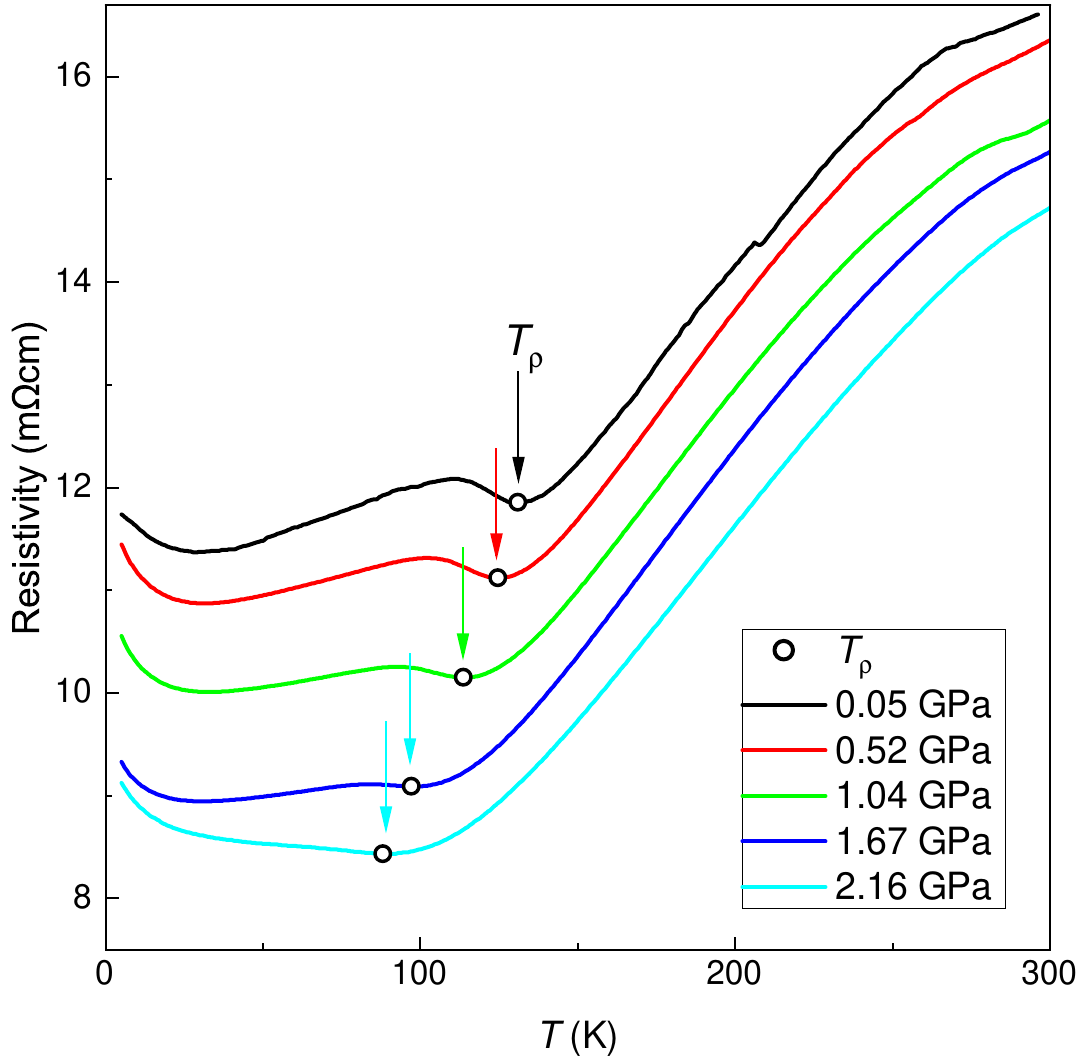}
 \caption{\label{fig:rho}
 Temperature dependence of the electrical resistivity of
 \LaThreeTwoSeven\ measured in zero applied magnetic field at
 hydrostatic pressures of 0.05, 0.52, 1.04, 1.67, and 2.16~GPa.
 Open symbols mark $\Trho$, determined from parabolic fits in the
 vicinity of the corresponding resistivity minima. The minimum
 shifts to lower temperature with increasing pressure.}
\end{figure}

Figure~\ref{fig:rho} shows the temperature dependence of the
zero-field electrical resistivity of \LaThreeTwoSeven\ measured under
hydrostatic pressures from 0.05 to 2.16~GPa. The resistivity curves
exhibit a broad local minimum at a characteristic temperature
$\Trho$. With increasing pressure, this minimum shifts systematically
toward lower temperature. For each pressure, $\Trho$ was determined
by a parabolic fit in the vicinity of the resistivity minimum; the
resulting positions are indicated by open symbols in Fig.~\ref{fig:rho}.

The extended pressure range of the present resistivity measurements
allows the evolution of $\Trho$ to be compared directly with the
pressure dependence of the magnetic crossover $\Tcr$ extracted
from ZF-$\mu$SR. The decrease of $\Trho$ with pressure is consistent
with earlier reports
\cite{Wu_PRB_2001,Hou_CPL_2023,Wang_PRX_2024,
Khasanov_NatPhys_2025,Liu_arXiv_Transport_2026}.

\subsection{Pressure dependence of $T_{\rm SDW}$, $T_{\rm cr}$, and
$\Trho$}

Figure~\ref{fig:phase} compares the pressure evolution of the three
characteristic temperatures $T_{\rm SDW}$, $T_{\rm cr}$, and
$\Trho$. The SDW transition temperature was determined independently
from both ZF- and WTF-$\mu$SR measurements. In the ZF experiments,
$T_{\rm SDW}$ was obtained from the temperature dependence of the dominant
internal-field component $B_{{\rm int},2}(T)$ by fitting
Eq.~(\ref{eq:powerlaw}), as described above. In the WTF experiments,
$T_{\rm SDW}$ was determined from the recovery of the slowly relaxing WTF
asymmetry on warming, which reflects the disappearance of the magnetically
ordered volume. The corresponding WTF-$\mu$SR data and analysis are
presented in the Supplemental Material. For a common pressure dependence,
we combine the ZF-derived $T_{\rm SDW}$ values from the present study
with those determined from the temperature dependence of the internal
fields in Ref.~\onlinecite{Khasanov_NatPhys_2025}.

The determination of $T_{\rm cr}$ is intrinsically less precise, since it
is based on the extrapolated disappearance of the $f_1$ contribution rather
than on a sharp transition. We therefore retain the independent
zero-pressure values obtained from the GPS and GPD data sets as separate,
equally weighted estimates in determining $T_{\rm cr}(p)$ and refer to
$T_{\rm cr}$ throughout as a crossover scale.

For $\Trho$, the present measurements provide seven independently
determined resistivity-minimum temperatures at pressures between
0.0 and 2.16~GPa (Figs. \ref{fig:phase} and \ref{fig:rho}). These values were combined
with the previously published transport data of
Ref.~\onlinecite{Khasanov_NatPhys_2025} in a common linear fit,
using the same criterion for determining the positions of the
resistivity minima.

Linear fits to the pressure dependences of the three characteristic
temperatures (Fig.~\ref{fig:phase}) yield
\begin{equation}
\begin{aligned}
 T_{\rm SDW}(p) &= 150.6(3) + 2.65(24)p,\\
 T_{\rm cr}(p)  &= 136.0(3.0) - 1.3(2.7)p,\\
 T_\rho(p)      &= 132.0(1.6) - 22.3(1.4)p,
\end{aligned}
\label{eq:pressure_scales}
\end{equation}
where the temperatures are in kelvin and $p$ is in GPa.
The three temperature scales thus exhibit clearly different pressure
dependences. $T_{\rm SDW}$ increases moderately at
$2.65(24)$~K/GPa, whereas the pressure coefficient of $T_{\rm cr}$,
$-1.3(2.7)$~K/GPa, is statistically consistent with zero.
In striking contrast, $\Trho$ is rapidly suppressed with a pressure
coefficient of $-22.3(1.4)$~K/GPa.

The increase of $T_{\rm SDW}$ with pressure is consistent
with recent NMR measurements \cite{Zhao_SciBull_2025}.
Pressure-dependent electronic Raman measurements
also report an enhancement of the SDW gap and ordering temperature
under pressure, together with a broadening of the SDW-related
Raman peak, indicating enhanced damping of the excitation
\cite{Zhou_Raman_Pressure_2026}.
A similar pressure-induced enhancement of the magnetic
ordering temperature was observed by $\mu$SR in the closely
related bilayer nickelate La$_2$PrNi$_2$O$_{6.96}$
\cite{Khasanov_PRR_La2Pr_2025}. Conversely, the strong
suppression of $\Trho$ is qualitatively consistent with
the pressure evolution of the lower resistive anomaly
reported in other transport studies
\cite{Wu_PRB_2001,Hou_CPL_2023,Wang_PRX_2024,
Liu_arXiv_Transport_2026}.

The contrasting pressure dependences lead to a progressive separation
of all three characteristic temperature scales. With increasing
pressure, $T_{\rm SDW}$ shifts to higher temperature, $\Trho$ is rapidly
suppressed, while $T_{\rm cr}$ remains close to its zero-pressure value.
Near 2~GPa, the separation between $T_{\rm SDW}$ and $T_{\rm cr}$
exceeds 20~K, that between $T_{\rm cr}$ and $\Trho$ exceeds 40~K,
and that between $T_{\rm SDW}$ and $\Trho$ exceeds 60~K.

\section{Spin- and charge-ordered states in the $Amam$ and $Am2m$ structures} \label{sec:theory}

\subsection{Spin- and charge-ordering scenarios}  \label{sec:Spin-and_charge-ordering_scenarios}

The $Amam$ and $Am2m$ structures have closely related low-energy electronic
structures, but differ in an essential way for the relation between spin and
charge order. In the higher-symmetry $Amam$ structure, the two in-plane Ni
sites are equivalent, whereas the proposed polar $Am2m$ structure contains
inequivalent Ni sites and structurally induced checkerboard charge order (CO) already
at high temperature \cite{Misawa_arXiv_2026}. In the theoretical treatment,
the $Am2m$ phase is therefore represented by extending the low-energy
$Amam$ model with a charge-disproportionation term acting on the inequivalent
Ni sites, following the low-energy framework of Ref.~\onlinecite{Braz2026SignaturesMultiorbital}. The resulting low-energy band structure reproduces the principal
splitting found in the DFT calculation for the $Am2m$ structure, while the
overall low-energy dispersions remain closely related. Details of the DFT
and tight-binding comparison are provided in the Supplemental Material.
Recent first-principles calculations independently
emphasize the coupling between spin-stripe order, charge
disproportionation, and polar lattice distortions in
La$_3$Ni$_2$O$_7$ \cite{Li_SpinCharge_2026}.

\begin{figure*}[htb]
 \includegraphics[width=1.0\linewidth]{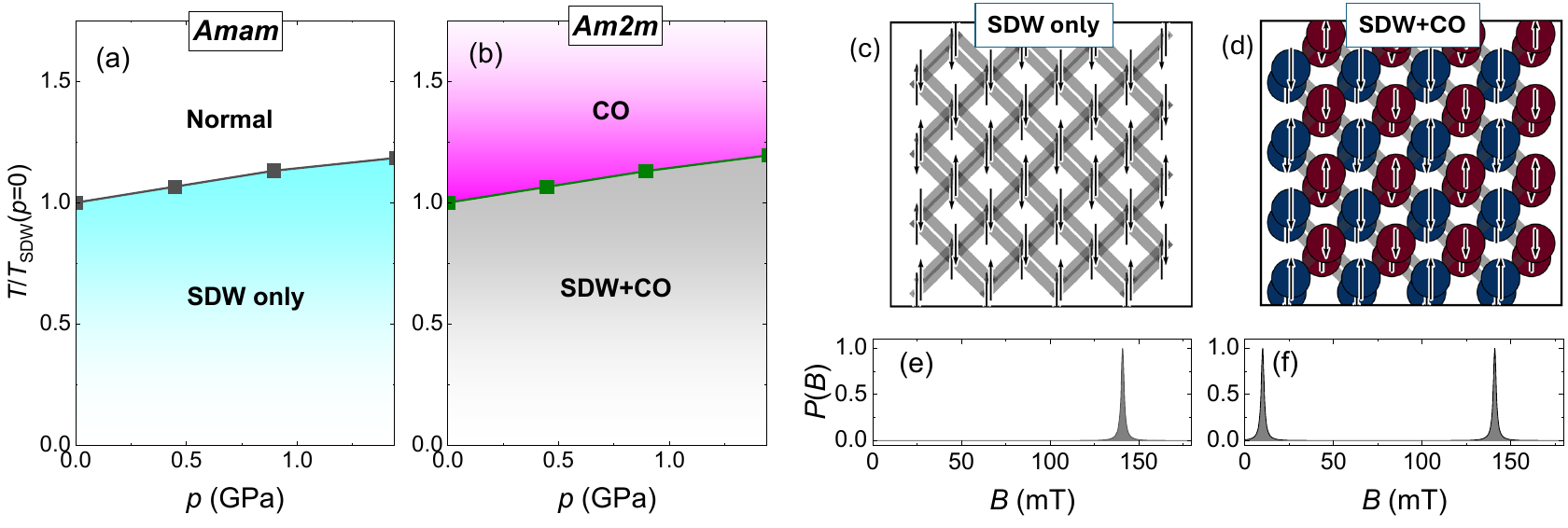}
 \caption{\label{fig:theory}
Comparison of the magnetic ordering scenarios in the $Amam$ and $Am2m$ structures of La$_3$Ni$_2$O$_7$ and their illustrative $\mu$SR signatures. (a), (b) Calculated mean-field phase diagrams shown as $T/T_{SDW}(p = 0)$ versus pressure. In the $Amam$ model, the double-stripe SDW develops from a paramagnetic state with equivalent Ni sites. In the $Am2m$ model, the SDW develops in the presence of structurally induced checkerboard charge order (CO), already present above the magnetic transition. (c), (d) Schematic representations of the corresponding magnetic configurations with equivalent and inequivalent ordered Ni moments, respectively. Arrows denote local magnetic moments, and colored circles indicate charge disproportionation. (e), (f) Illustrative magnetic-field distributions for an idealized equal-moment configuration and the neutron-derived magnetic structure, respectively. The peak positions in (f), 10 and 141 mT, and their equal integrated weights follow the previous dipolar-field calculation for the neutron-derived structure in Ref.~\onlinecite{Plokhikh_PRR_2026}. Neither distribution constitutes a direct calculation of the $\mu$SR response of the present Hartree–Fock solutions. The illustrative Lorentzian widths are identical in (e) and (f),
 and the total integrated spectral weight is kept the same in both panels.
 The calculated ideal spectral weights need not equal the measured
 component fractions.}
\end{figure*}

Figure~\ref{fig:theory} summarizes the calculated mean-field phase diagrams for the two structural models. In the $Am2m$ structure, the crystallographic inequivalence of the Ni sites acts as an effective symmetry-breaking field in the charge sector, inducing a finite checkerboard charge disproportionation already in the paramagnetic state. Consequently, this structurally induced charge order is distinct from a spontaneous electronic charge-density wave (CDW) instability. Upon cooling, the SDW develops directly within this charge-disproportionated background, and the inequivalent Ni sites acquire different ordered magnetic moments as soon as magnetic order sets in [Fig.~\ref{fig:theory}(d)]. In contrast, the crystallographically equivalent Ni sites of the $Amam$ structure carry equal moment amplitudes in the double-stripe SDW solution obtained within our Hartree–Fock calculations [Fig.~\ref{fig:theory}(c)]. No additional spontaneous checkerboard charge-ordering instability is obtained within the investigated parameter regime. This does not exclude the possibility that such an instability could occur for different microscopic parameters or upon including additional electronic or lattice degrees of freedom.

The distinct temperature evolutions of the site-resolved magnetic moments in the two structural models are illustrated in Fig. S5 of the Supplemental Material. While the moment amplitudes remain equivalent in the $Amam$ solution, they become inequivalent immediately below the SDW transition in the $Am2m$ model. The latter behavior is qualitatively consistent with the differentiation of ordered Ni moments inferred from neutron diffraction. The magnitude of this differentiation, however, is underestimated by the present mean-field treatment.

The contrasting $\mu$SR signatures of magnetic structures
with comparable Ni moments and stripe-like structures
containing nominally nonmagnetic stripes were already
discussed in Ref.~\onlinecite{Khasanov_NatPhys_2025}.
While the former produces a predominantly single high-field
peak, the latter gives rise to both high- and low-field
contributions.  Neutron-diffraction measurements~\cite{Plokhikh_PRR_2026} on the same sample reveal a pronounced differentiation of the ordered Ni moments, with the nominally nonmagnetic stripes carrying small but finite moments of approximately 0.05$\mu_B$, compared with approximately 0.66$\mu_B$ on the strongly magnetic stripes. The present Hartree–Fock calculations for the $Am2m$ structure reproduce the emergence of inequivalent moment amplitudes, although the calculated differentiation is substantially weaker than that inferred from neutron diffraction. The comparison should therefore be regarded as qualitative. Dipolar-field calculations based on the neutron-derived magnetic structure yield two characteristic internal fields of approximately 141 and 10 mT, in close agreement with the experimentally resolved field scales. Figs.~\ref{fig:theory}(e) and (f) illustrate the contrasting $\mu$SR responses expected for the idealized equal-moment configuration and the neutron-derived magnetic structure, respectively.

\subsection{Pressure evolution of the SDW instability}

Both structural models exhibit a pressure-induced enhancement of the
SDW instability, reflecting the similarities in their underlying
low-energy electronic structures. Within the present theoretical
framework, the effect of pressure is incorporated primarily through
the evolution of the crystal-field splitting between the Ni
$d_{x^2-y^2}$ and $d_{3z^2-r^2}$ orbitals. This evolution drives the
$d_{3z^2-r^2}$ orbital closer to half filling, while the
$d_{x^2-y^2}$ orbital approaches quarter filling. Although both
orbitals contribute to the magnetic instability at low pressure,
the relative importance of the $d_{3z^2-r^2}$ orbital increases
under compression.

The resulting enhancement of $T_{\rm SDW}$ in both structural models
[Fig.~\ref{fig:theory}(a) and (b)] is qualitatively consistent with
the experimentally observed positive pressure coefficient.
The calculated pressure-induced increase of $T_{\rm SDW}$ is,
however, considerably stronger than that observed experimentally. Given the approximate treatment
of pressure and the limitations of the mean-field approximation,
the calculated phase diagrams should primarily be interpreted
in terms of the qualitative evolution of the magnetic instability.
The pressure dependence of $T_{\rm SDW}$ alone therefore does not
discriminate between the two structural scenarios.

\section{Discussion} \label{sec:discussion}

\subsection{Nature of the SDW state}

The two high-field components resolved in the present $\mu$SR measurements
may be related to the magnetic structures previously identified by neutron
diffraction on the same \LaThreeTwoSeven\ sample. The double-stripe SDW
order contains two magnetic propagation vectors,
$\mathbf{q}_1=(0,\frac{1}{2},0)$ and
$\mathbf{q}_2=(\frac{1}{2},\frac{1}{2},0)$, corresponding to two distinct
magnetic stacking configurations \cite{Plokhikh_PRR_2026}. Their
coexistence therefore provides a natural microscopic framework for the two
high-field magnetic environments represented by components 1 and 2.
Dipolar-field calculations for the DFT-derived muon stopping site and the
neutron-derived magnetic structures support this interpretation. For the
same local-field scale of approximately 140~mT, ordered Ni moments of about
$0.655\,\mu_{\rm B}$ and $0.66\,\mu_{\rm B}$ are required for the two
stacking configurations, respectively \cite{Plokhikh_PRR_2026}.
For identical ordered moment amplitudes, the two magnetic stacking configurations are expected to produce slightly different local fields at the muon stopping site. Although this provides a plausible microscopic origin of the experimentally resolved high-field components $B_{{\rm int},1}$ and $B_{{\rm int},2}$, the difference estimated from the previous dipolar-field calculations is smaller than the observed splitting. Additional contributions, such as differences in the ordered moment amplitudes or local magnetic environments, may therefore be relevant. A unique assignment of components 1 and 2 to $\mathbf{q}_1$ and $\mathbf{q}_2$ cannot presently be established.

While the two high-field components can plausibly be
associated with the two magnetic stacking configurations
identified by neutron diffraction, the low-field component
$B_{{\rm int},3}$ provides qualitatively different information
about the distribution of ordered Ni moments within the SDW
state. Its presence is consistent with a pronounced
differentiation of the ordered Ni moments, as illustrated
by the two-peak field distribution in Fig.~\ref{fig:theory}(f).

The persistence of the low-field component throughout the magnetically ordered state provides an important constraint on the possible temperature evolution of the magnetic structure. In particular, it is compatible with a differentiation of the ordered Ni moments already at the onset of the SDW transition, as naturally obtained for the structurally inequivalent Ni sites in the $Am2m$ model.  We emphasize, however, that the internal field at the muon stopping site is determined by the spatial arrangement and vector sum of the surrounding magnetic moments rather than solely by their individual amplitudes. Consequently, the observation of a low-field component does not, by itself, uniquely establish the differentiation of the Ni moments or the underlying structural symmetry. Nevertheless, when considered together with the neutron-diffraction results and the proposed polar crystal structure, the present observations lend support to an SDW developing within a pre-existing charge-disproportionated background. The mean-field results in Fig. S5 illustrate the natural emergence of inequivalent ordered moments in such a scenario.
A recent $^{139}$La-NQR reanalysis within the $Am2m$
structure independently supports a large--tiny
spin-stripe state associated with these inequivalent
Ni sites \cite{Yashima_arXiv_Am2m_2026}.
The SDW therefore develops on a pre-existing
charge-disproportionated background, naturally allowing
strongly different ordered moments and the coexistence
of high- and low-field magnetic environments.

\subsection{Relation of the 120--130 K resistive anomaly to charge order}

We now turn specifically to the lower transport anomaly at $\Trho$.
Although this temperature scale is most prominently identified through the
resistivity, signatures in a similar temperature range have also been
reported in optical conductivity and, more weakly, in magnetic
susceptibility \cite{Liu_NatCommun_2024,Wu_PRB_2001}. Importantly, however,
bulk-sensitive probes provide no clear evidence for a separate phase
transition at this temperature. Specific-heat measurements, which directly
probe the bulk thermodynamic response, reveal no pronounced anomaly near
120~K \cite{Liu_SCMPA_2023}. Likewise, bulk-sensitive microscopic NMR/NQR
measurements predominantly identify charge and magnetic responses on a
temperature scale close to $T_{\rm SDW}$, without resolving a separate
transition at $\Trho$
\cite{Kakoi_JPSJ_2024,Luo_CPL_2025,Yashima_JPSJ_2025}. Consistently, the
present $\mu$SR measurements reveal no corresponding reconstruction of the
resolved internal fields or magnetic fractions at $\Trho$.

Ultrafast optical pump--probe measurements have
reported distinct electronic responses near 140 and 115~K,
interpreted as coexisting SDW and nonmagnetic charge-order
phenomena \cite{Wu_PRB_Optical_2025}. These observations suggest that additional electronic
changes may occur within the SDW state, but they do not
establish that the lower-temperature resistive anomaly
corresponds to a secondary checkerboard charge-ordering
transition accompanied by a substantial reconstruction
of the ordered magnetic state.

The theoretical scenarios discussed in Sec.~\ref{sec:Spin-and_charge-ordering_scenarios}  provide a framework for assessing the possible interpretation of the lower-temperature resistive anomaly as a charge-ordering transition. In the $Am2m$ scenario, the checkerboard charge disproportionation is associated with the structural inequivalence of the Ni sites and is therefore already present above the SDW transition. No additional spontaneous checkerboard charge-ordering transition is required to account for the differentiation of the ordered Ni moments.
For the $Amam$ structure, the present mean-field calculations yield a double-stripe SDW state with equivalent moment amplitudes. Although a secondary checkerboard CDW instability is not obtained within the investigated parameter regime, its possible occurrence cannot be excluded on theoretical grounds. Given the coupling between the spin and charge degrees of freedom, a sufficiently strong secondary charge modulation could redistribute the ordered Ni moments and thereby modify the static local-field distribution.

The absence of a detectable reconstruction of the local magnetic fields at $T_{\rho}$ therefore disfavors a secondary charge-ordering transition involving a substantial redistribution of the ordered moments. This argument does not, however, exclude charge or orbital instabilities that couple only weakly to the static magnetic structure.
Furthermore, the present measurements cannot uniquely distinguish a charge disproportionation established above the magnetic transition from a secondary charge modulation induced simultaneously with the SDW through symmetry-allowed coupling between the spin and charge order parameters. The latter possibility would likewise not require a separate charge-ordering transition at $T_{\rho}$. The experimental observations and theoretical considerations suggest that the 120–130 K resistive anomaly is unlikely to originate from the onset of a secondary checkerboard charge modulation that substantially reconstructs the existing SDW state. Its microscopic origin may instead involve more subtle electronic or lattice-related changes within the magnetically ordered phase.

\subsection{Pressure separation of the magnetic and transport scales}

At ambient pressure, the magnetic crossover temperature $\Tcr$ and the
resistive anomaly temperature $\Trho$ lie close to each other, leaving
their possible connection ambiguous. Hydrostatic pressure provides a
direct way to distinguish between these two phenomena. As summarized
in Fig.~\ref{fig:phase}, $\Tcr$ remains nearly pressure independent,
whereas $\Trho$ is rapidly suppressed with increasing pressure.
Consequently, the two temperature scales progressively separate,
reaching a difference of more than 40~K near 2~GPa.

Importantly, the strong pressure-induced suppression of $\Trho$
has no corresponding signature in the ZF-$\mu$SR response.
Neither the resolved internal fields nor the magnetic fractions
$f_1$ and $f_2$ exhibit an anomaly that follows the $\Trho(p)$
line. This observation also constrains the theoretical
interpretation. If the resistive anomaly were associated with a secondary checkerboard charge-ordering instability involving a substantial redistribution of the ordered Ni moments, one would expect a corresponding modification of the static local-field distribution that follows $T_\rho$ under pressure. No such behavior is resolved experimentally. The distinctly different pressure dependences of $T_{cr}$ and $T_\rho$ therefore provide strong evidence against identifying the transport anomaly with the observed magnetic crossover.
Meanwhile, both structural models qualitatively reproduce the experimentally observed enhancement of the SDW instability under pressure, although the calculated pressure coefficients are larger than the experimental value. These results suggest that the pressure-induced evolution of the underlying electronic structure favors magnetic order, irrespective of whether the Ni sites are crystallographically equivalent or inequivalent.

\subsection{Microscopic interpretation of the magnetic crossover}

The temperature evolution of the magnetic fractions provides a natural
interpretation of the crossover at $\Tcr$. The high-statistics data show
that $f_1$ decreases strongly on warming, whereas the other two oscillating
fractions, $f_2$ and $f_3$, remain approximately temperature independent
over the same temperature range. At the same time, the nonoscillating,
fast-relaxing magnetic fraction $f_4$ increases in correlation with the
suppression of $f_1$. Importantly, the sum $f_1+f_4$ remains approximately
constant over the main crossover region [Fig.~\ref{fig:gps}(e)],
demonstrating that the decrease of $f_1$ is largely compensated by the
increase of $f_4$. A well-defined local field gives rise to a resolvable
muon precession, whereas a reduced magnetic correlation length or enhanced
stacking disorder broadens the local-field distribution and causes rapid
dephasing. The nearly compensating evolution of $f_1$ and $f_4$ is therefore
consistent with a redistribution from the resolved component 1 toward the
broad, fast-relaxing component 4, reflecting a progressive loss of magnetic
coherence within part of the SDW state
\cite{Khasanov_NatPhys_2025}. Consequently, $\Tcr$
characterizes a magnetic crossover within the already ordered SDW state
rather than the onset or disappearance of bulk static magnetism.

A possible microscopic insight into this crossover is provided by recent
$^{17}$O-NMR measurements, which indicate a subtle reconfiguration of the
relative spin orientation between the two NiO$_2$ layers near
$T_A\simeq115$~K
\cite{Lee_JPSJ_2026}.
Although $T_A$ lies below the ambient-pressure
$\Tcr\simeq130$--140~K, the latter represents a broad crossover rather
than a sharply defined transition. The two observations may therefore
reflect different aspects of a gradual rearrangement of the interlayer
magnetic correlations. In particular, spatial variations in the
interlayer spin orientation or stacking coherence could broaden the
local-field distribution detected by $\mu$SR without substantially
changing the magnitudes of the ordered moments. Importantly, the NMR
measurements were performed only at ambient pressure, where $\Tcr$
and $\Trho$ are close to each other. Consequently, they cannot establish
whether the observed spin reconfiguration is associated with the magnetic
crossover or with the resistive anomaly. Our pressure-dependent
measurements demonstrate that these two temperature scales evolve
independently, raising the possibility that the NMR anomaly is related
to $\Tcr$ rather than directly to $\Trho$. Pressure-dependent NMR
measurements specifically resolving this low-temperature spin
reconfiguration could help determine whether it tracks $\Tcr$ or
$\Trho$.

\section{Summary and conclusions}
\label{sec:conclusions}

In this work, we combine zero-field $\mu$SR and
electrical-resistivity measurements under hydrostatic pressure with
theoretical analysis to distinguish the magnetic and transport temperature
scales in \LaThreeTwoSeven\ and clarify their relationship to the underlying
spin- and charge-ordered states. Across the investigated pressure range,
ZF-$\mu$SR measurements reveal that the high-field part of the
internal-field distribution consists of two distinct components, which
can be plausibly associated with the two magnetic stacking configurations
of the double-stripe SDW state identified by neutron diffraction
on the same sample \cite{Plokhikh_PRR_2026}.
Upon warming, the magnetic fraction associated with one of these
high-field components is strongly suppressed at a characteristic
crossover scale $T_{\rm cr}\simeq130$--140~K, with its decrease
largely compensated by an increase in the broad, fast-relaxing
magnetic contribution.

At ambient pressure, the three characteristic temperatures,
$T_{\rm SDW}$, $T_{\rm cr}$, and $\Trho$, lie within a relatively
narrow temperature interval, making it difficult to establish
their relationship from their temperature proximity alone.
Hydrostatic pressure clearly separates all three scales:
$T_{\rm SDW}$ increases moderately, $T_{\rm cr}$ remains nearly
pressure independent, and $\Trho$ is rapidly suppressed.
Near 2~GPa, the separation between $T_{\rm cr}$ and $\Trho$
exceeds 40~K, while that between $T_{\rm SDW}$ and $\Trho$
exceeds 60~K. Moreover, no corresponding anomaly is observed
in either the internal magnetic fields or the magnetic fractions
upon crossing the pressure-dependent $\Trho(p)$.
The magnetic crossover and the transport anomaly therefore
represent distinct phenomena within the magnetically ordered state.

The theoretical comparison demonstrates that the structural
inequivalence of the Ni sites in the polar $Am2m$ phase naturally
leads to inequivalent ordered magnetic moments already at the
onset of the SDW transition. This scenario is qualitatively
consistent with the persistence of distinct local magnetic
environments throughout the magnetically ordered state and with
the moment differentiation inferred from neutron diffraction.
Although the present calculations do not uniquely establish the
underlying crystallographic symmetry, they illustrate how the
coupling between the lattice, charge, and spin degrees of freedom
may account for the observed magnetic structure.
Taken together, our experimental and theoretical results do not
support the scenario in which the resistive anomaly originates
from a secondary charge-ordering transition accompanied by a
substantial redistribution of the ordered magnetic moments,
as such a redistribution would be expected to produce detectable
changes in the local magnetic fields probed by ZF-$\mu$SR.
More subtle electronic or structural changes within the
established SDW state remain possible and require further
investigation.

\begin{acknowledgments}
The authors acknowledge support for the high-pressure resistivity experiments through the DEMETER Center at the Department of Physics of the University of Z\"{u}rich.
R.K. and Z.G. acknowledge financial support from the Swiss National Science Foundation (SNSF) through Grant No.~2026-12620.
M.S.P. and D.J.G. acknowledge support from the Swiss National Science Foundation (SNSF) through Grant No.~200021E\_238113.
The work of I.B. and V.S. is supported by the NCCR Muoniverse, a National Centre of Competence in Research, funded by the Swiss National Science Foundation (grant number 51NF-0${\_}$229254).
L.B.B. and I.E. thank Steffen B\"otzel for fruitful discussions.
L.B.B. acknowledges financial support from the S\~ao Paulo Research
Foundation (FAPESP) under Grants No.~2023/14902-8 and
No.~2025/17852-7. L.G.G.V.D.S. acknowledges financial support from
CNPq (Grant No.~312622/2023-6) and FAPESP
(Grant No.~2022/15453-0). D.D.R. acknowledges financial
support from FAPESP under Grants No.~2023/03493-0,
No.~2023/09820-2, and No.~2025/08647-0, as well as computational
resources provided by CENAPAD-SP and the Laborat\'orio Nacional de
Computa\c{c}\~ao Cient\'ifica (LNCC) through the Santos Dumont
supercomputer.
\end{acknowledgments}

\bibliography{La327_references}

\end{document}